\documentclass[%
 reprint,
 amsmath,amssymb,
 aps,
]{revtex4-2}

\usepackage{graphicx}
\usepackage{dcolumn}
\usepackage{bm}

\begin{document}

\preprint{APS/123-QED}

\title{Magnetic structure prediction with $\mathrm{E}(3)$-equivariant graph neural networks}

\author{Jiefeng Ye}
\thanks{These authors contributed equally to this work.}

\author{Haotian Liu}
\thanks{These authors contributed equally to this work.}

\author{Yongping Zheng}
 \email{zyp@fjnu.edu.cn}

\author{Zhigao Huang}

\author{Jian-Min Zhang}%
 \email{jmzhang@fjnu.edu.cn}

\affiliation{%
 Fujian Provincial Key Laboratory of Quantum Manipulation and New Energy Materials, College of Physics and Energy,\\Fujian Normal University, Fuzhou 350117, China
 }%

\date{\today}

\begin{abstract}
Atomic-scale spin arrangements in crystals underpin diverse emergent quantum phenomena and spintronic functionalities. Predicting magnetic configurations remains challenging owing to the vast space of possible spin orientations, while experimental constraints leave most magnetic structures undetermined. Recent approaches to magnetic structure prediction~\cite{huebsch2021benchmark,zhou2026magnetic,li2026symmetry,nomoto2026systematic} typically combine symmetry-guided candidate enumeration with first-principles energy screening, a strategy that remains computationally demanding and has limited applicability to low-symmetry systems. Here we present an E(3)-equivariant graph neural network that directly predicts atom-resolved magnetic configurations from crystal structures alone. The network learns local geometric representations through self-supervised pretraining on a large dataset of crystal structures from the Materials Project and is subsequently fine-tuned on approximately 2,500 magnetic structures from MAGNDATA to predict atomic magnetic moments as axial vectors. High-throughput density functional theory (DFT) calculations demonstrate the energetic viability and fidelity of the predicted magnetic configurations. The resulting DFT-converged states further enable iterative model refinement, improving predictive accuracy. Finally, large-scale predictions reveal a rich landscape of spin arrangements and facilitate the exploration of emergent physical properties. Our work establishes a scalable and iterative framework for predicting complex magnetic structures and accelerating the discovery of functional magnetic materials.
\end{abstract}
\maketitle

\section{INTRODUCTION}

The diversity of magnetic order in crystals underpins a wide range of emergent phenomena and technological applications, from data storage and spintronics to quantum technologies\cite{yang2022two, rimmler2025non, lachance2020entanglement}. In the absence of spin--orbit coupling, the rotational degrees of freedom in spin space are decoupled from those in real space. This independence forms the basis of spin space group theory, which provides a unified symmetry description of diverse magnetic structures\cite{chen2024enumeration,jiang2024enumeration,xiao2024spin,liu2026symmetry}. The rich symmetry landscape of magnetic structures governs phenomena ranging from nonrelativistic spin splitting\cite{vsmejkal2022beyond,krempasky2024altermagnetic,jungwirth2026symmetry} and anomalous Hall effects in antiferromagnets\cite{chen2014anomalous, nakatsuji2015large, takagi2025spontaneous} to unconventional magnon excitations\cite{chen2025unconventional, liu2026observation} and quantum-geometric effects\cite{wang2023quantum, zhu2025magnetic, yuan2026quantum}. Predicting these symmetry-dependent phenomena, however, requires knowledge of the underlying atomic-scale magnetic structure.

Yet for most magnetic materials, the crystal structure is known but the magnetic order remains undetermined. The Materials Project (MP) reports collinear magnetic configurations for more than 65,000 compounds\cite{jain2013materials,horton2019high}, whereas MAGNDATA catalogues only about 2,500 experimentally determined magnetic structures\cite{gallego2016magndata, gallego2016magndata2}. This disparity largely reflects the challenges of experimentally resolving magnetic order, as neutron diffraction requires access to large-scale facilities and often involves complex magnetic structure refinement. Computational prediction is also demanding. First-principles calculations depend sensitively on the initial spin state, yet the continuous orientational degrees of freedom of atomic moments give rise to a vast configurational space that precludes exhaustive search.

Recent advances in magnetic structure prediction have largely relied on symmetry-guided enumeration to reduce the vast configurational space to a tractable set of representative spin arrangements for energy screening using density functional theory (DFT)\cite{huebsch2021benchmark,zhou2026magnetic, li2026symmetry, nomoto2026systematic}. These symmetry-based approaches have substantially advanced the systematic exploration of magnetic structures. However, symmetry alone does not generally fix the relative spin orientations, leaving continuous degrees of freedom even within a given symmetry class. Restricting the search to a finite set of candidates can therefore exclude physically relevant configurations, whereas broader sampling increases the cost of DFT screening. Such omissions are more likely in low-symmetry systems, where magnetic moment orientations are less constrained\cite{zhou2026magnetic,li2026symmetry}. Beyond symmetry constraints, energetically favoured spin arrangements are determined by material-specific magnetic interactions shaped by local chemical and geometric environments. Machine learning has proved effective in characterizing such environments\cite{xie2018crystal,batzner2022e3, Abhijatmedhi2026Universal}, yet its application to predicting magnetic order remains limited by the scarcity of experimentally determined magnetic structures.

\begin{figure*}
\includegraphics[width=\textwidth]{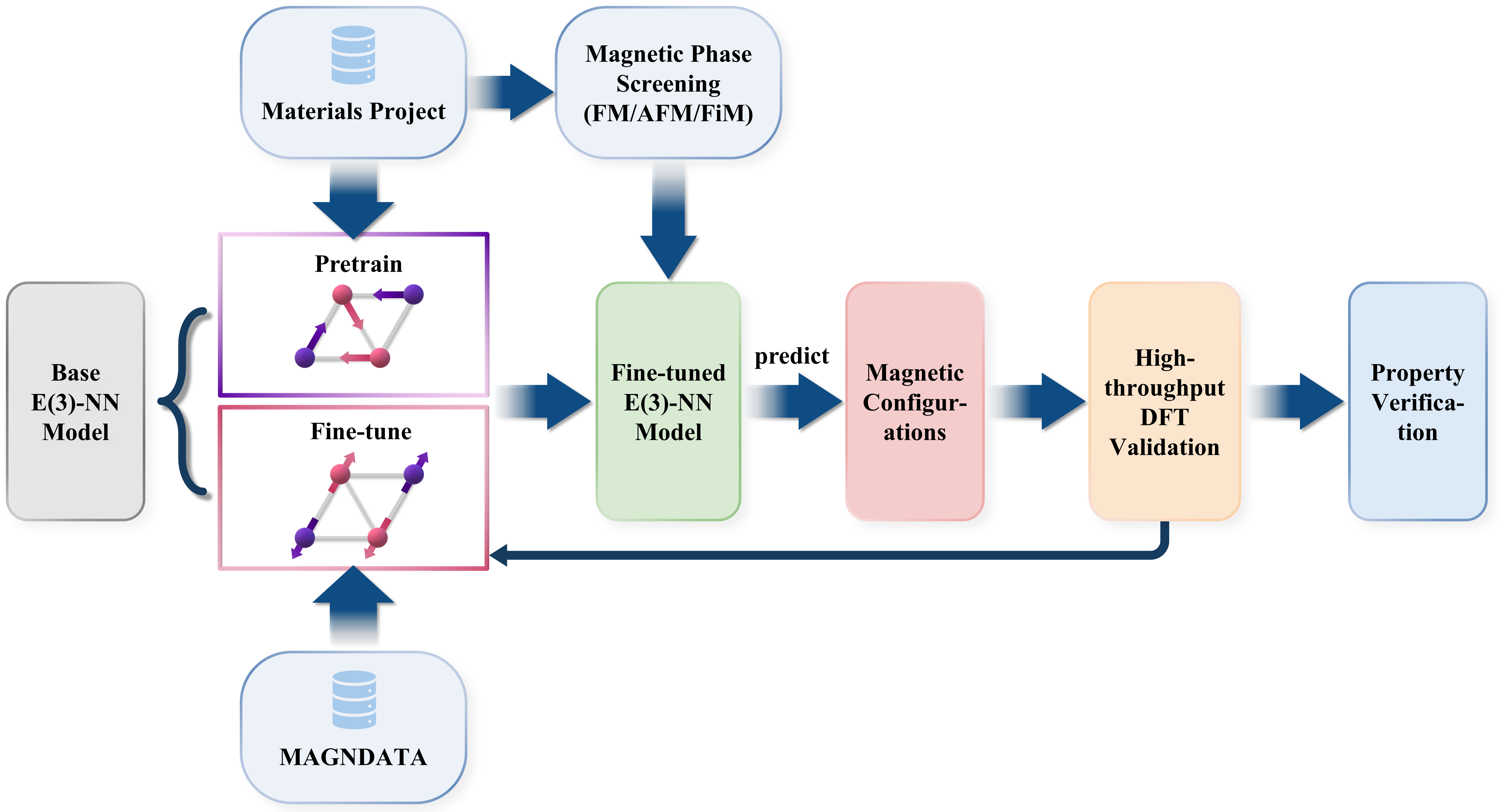}
\caption{\label{fig1}Schematic illustration of the closed-loop framework for magnetic configuration prediction. The E(3)-equivariant graph neural network is first pretrained on large-scale crystal structures and subsequently fine-tuned using literature-reported magnetic configurations. The fine-tuned model is then applied to magnetic crystals to predict magnetic configurations, which are systematically validated through high-throughput DFT calculations, with the resulting data fed back into the training set for iterative fine-tuning. All calculated magnetic states undergo symmetry analysis and property verification. 
}
\end{figure*}

Here we develop an E(3)-equivariant graph neural network to predict candidate magnetic configurations directly from crystal structures without explicitly enumerating spin arrangements (Fig.~\ref{fig1}). To address the scarcity of magnetic structure data, we employ geometry-guided self-supervised pretraining on crystal structures from the Materials Project to learn directional representations of local atomic environments. Subsequent fine-tuning on MAGNDATA enables the network to predict atomic magnetic moment directions as axial vectors. High-throughput noncollinear DFT calculations on 11,885 materials demonstrate close agreement between the predicted and DFT-converged magnetic moment directions and assess the energetics of the resulting spin arrangements. Feeding these converged magnetic states back into the training set establishes a closed-loop framework for iterative refinement, improving predictive accuracy. Finally, we classify the resulting magnetic structures and identify symmetry-allowed physical responses through magnetic symmetry analysis, illustrating selected responses with electronic structure calculations.

\section{Equivariant Graph Neural Network}
\label{sec:model}
\subsection{Architecture}

\begin{figure*}
\includegraphics[width=\textwidth]{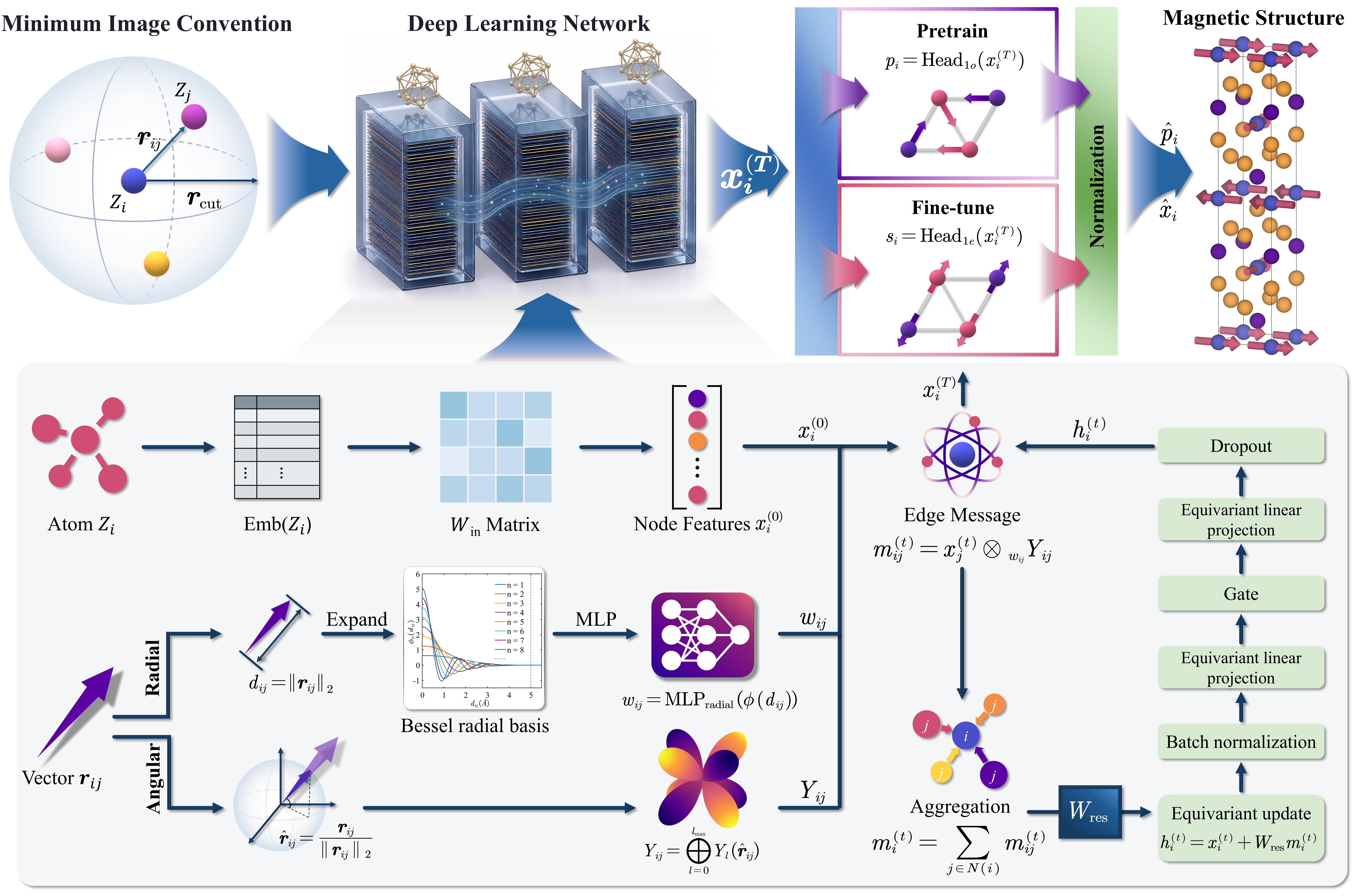}
\caption{\label{fig2}
Architecture of the E(3)-equivariant graph neural network model. Periodic crystal structures are first processed using the minimum image convention and converted into graph representations. The lower panel illustrates the equivariant message-passing architecture, where atomic features and geometric information are encoded to update node representations while preserving E(3) symmetry. The resulting node representations are used for pretraining and subsequent fine-tuning, enabling the prediction of atom-resolved magnetic configurations. Arrows indicate the information flow between different components of the network.
}
\end{figure*}

Magnetic configurations are intrinsically coupled to the symmetry of their parent crystals, transforming equivariantly across reference frames while preserving geometric consistency. Specifically, atomic magnetic moments are axial vectors that transform according to the axial-vector representation of the orthogonal group $O(3)$, satisfying $\mathbf{m}_i\rightarrow \det\left(g\right) g\mathbf{m}_i$ for any $g\in O\left( 3 \right) $. Therefore, we formulate magnetic structure prediction as learning an $O(3)$-equivariant mapping $f_{\theta}:\mathcal{R} \rightarrow \mathcal{M} $, where $\mathcal{R}$ denotes crystal structures characterized by atomic species, periodic atomic positions, and lattice vectors, and $\mathcal{M}$ represents atom-resolved magnetic configurations. The model employs irreducible representations of O(3) to propagate hidden features, ensuring that all intermediate quantities transform consistently under spatial rotations and inversion. This symmetry constraint enables the prediction of magnetic moments while preserving the underlying geometric structure of the crystal.

\subsubsection{Geometric Representation}
To account for the translational symmetry inherent to crystalline materials, we represent each structure as a periodic graph constructed using the minimum image convention (MIC), which provides a unique description of local atomic environments across periodic boundaries, as illustrated in Fig.~\ref{fig2}. The graph $G = (V, E)$ consists of atomic nodes $i \in V$ and directed edges $\left( i,j \right) \in E$ connecting neighboring atoms within a cutoff radius. Each node is initialized by the atomic number $Z_i$, while edge attributes are determined from the periodic displacement vector 
\begin{equation}
\label{eq:disp}
\mathbf{r}_{ij}=\mathbf{r}_j-\mathbf{r}_i+\sum_k{n_k\mathbf{a}_k} \;,
\end{equation}
where $\mathbf{a}_k$ are lattice vectors and the integer translations $n_k$ are selected according to MIC to minimize the interatomic separation. The corresponding distance is defined as 
\begin{equation}
\label{eq:dist}
d_{ij}=\left\| \mathbf{r}_{ij} \right\| _2 \;,
\end{equation}
and an edge is retained when $0 < d_{ij} \leq r_c$, with the cutoff radius set to $r_c=5.0$~\AA.

To preserve equivariance under arbitrary spatial transformations, hidden node features are represented as direct sums of irreducible representations of the orthogonal group $O(3)$:
\begin{equation}
\label{eq:irrep}
H_{hidden}=h_0\times 0e\oplus h_{1o}\times 1o\oplus h_{1e}\times 1e\oplus h_{2e}\times 2e \;.
\end{equation}
Here, $0e$, $1o$, $1e$ and $2e$ correspond to scalar, polar-vector, axial-vector, and second-order symmetric traceless tensor features, respectively. The corresponding multiplicities are $h_0 = 64$, $h_{1o} = 32$, $h_{1e} = 32$, and $h_{2e} = 16$.

The structural information is encoded through atomic and geometric representations, where atomic identities are represented as node features and local geometric environments are described by edge features, as shown in the lower panel of Fig.~\ref{fig2}. Atomic species are first mapped to learnable scalar embeddings and subsequently lifted into the equivariant feature space through an equivariant linear projection. The initial node features $x_{i}^{(0)}$ are defined as
\begin{equation}
\label{eq:init}
x_{i}^{(0)}=W_{\mathrm{in}}\cdot \mathrm{Emb(}Z_i) \;,
\end{equation}
where $\operatorname{Emb}(Z_i)$ denotes the learnable embedding of the atomic species and $W_{\mathrm{in}}$ represents an equivariant linear projection.

The geometric environment of each atom is encoded through edge-wise radial and angular features derived from the relative displacement vector $\mathbf{r}_{ij}$. The radial component captures distance-dependent interactions, whereas the angular component is represented by spherical harmonics to preserve rotational equivariance during message construction. The interatomic distance $d_{ij}$ is expanded using a Bessel radial basis:
\begin{equation}
\label{eq:bessel}
\phi_n(d_{ij})=\frac{\sin\!\left(n \pi d_{ij} / r_c\right)}{\max(d_{ij}, \epsilon)}\, f_{\mathrm{cut}}(d_{ij}) \;,
\end{equation}
where $n = 1, 2, \ldots, N_{\mathrm{m}}$ with $N_{\mathrm{m}} = 48$. A smooth cutoff function is introduced to continuously truncate the radial basis at the cutoff boundary:
\begin{equation}
\label{eq:cut}
f_{\mathrm{cut}}(d)=1 - 6t^5 + 15t^4 - 10t^3 \;,
\end{equation}
where
\begin{equation}
t=\min\!\left(\max\!\left(\frac{d}{r_c}, 0\right),1\right) \;.
\end{equation}
The radial embedding is subsequently mapped to distance-dependent tensor-product weights $w_{ij}$ through a radial multilayer perceptron (MLP):
\begin{equation}
\label{eq:radial_weight}
w_{ij}=\operatorname{MLP}_{\mathrm{radial}}\left(\phi(d_{ij})\right).
\end{equation}

The angular information encoded in the interatomic vectors is expanded in the basis of real spherical harmonics defined on the unit sphere:
\begin{equation}
\label{eq:sh}
Y_{ij}=\bigoplus_{l=0}^{l_{\max}}{Y_l\left( \hat{\boldsymbol{r}}_{ij} \right)} \;.
\end{equation}
where $\hat{\boldsymbol{r}}_{ij}=\boldsymbol{r}_{ij}/\left\| \boldsymbol{r}_{ij} \right\| _2$ denotes the normalized bond direction. The angular expansion is truncated at $l_{\max}=2$. Each spherical-harmonic channel transforms according to an irreducible representation of $O(3)$ characterized by angular order $l$ and parity $(-1)^l$. The radial weights are subsequently combined with the angular representations through tensor products, preserving the $O(3)$ equivariant transformation properties of the resulting edge representations.

\subsubsection{Equivariant Message Passing}
\label{sec:mp}

The model employs three stacked equivariant message-passing layers, as illustrated in Fig.~\ref{fig2}. At layer $t$, the edge message $m_{ij}^{(t)}$ transmitted from atom $j$ to atom $i$ is constructed by coupling node features with angular edge representations through a fully connected equivariant tensor product:
\begin{equation}
\label{eq:msg}
m_{ij}^{(t)}=x_j^{(t)}\otimes_{w_{ij}} Y_{ij} \;.
\end{equation}
Here, $\otimes_{w_{ij}}$ denotes a fully connected equivariant tensor product with distance-dependent coupling weights $w_{ij}$. The messages are aggregated over neighboring atoms:
\begin{equation}
\label{eq:agg}
m_i^{(t)}=\sum_{j \in \mathcal{N}(i)} m_{ij}^{(t)} \;.
\end{equation}
The node representations are subsequently updated through a residual equivariant transformation:
\begin{equation}
\label{eq:update}
h_{i}^{(t)}=x_{i}^{(t)}+W_{\mathrm{res}}m_{i}^{(t)} \;.
\end{equation}

The hidden representation $h_i^{(t)}$ comprises $O(3)$ irreducible representations of types $0e$, $1o$, $1e$, and $2e$. To introduce nonlinearities while preserving equivariance, we employ a gated equivariant activation mechanism. After equivariant batch normalization and linear projections, scalar components are activated by SiLU, whereas non-scalar components are modulated by sigmoid gates derived from scalar features:
\begin{equation}
\operatorname{Gate}(h)=\left[\operatorname{SiLU}(h_{0e}),\sigma(g(h_{0e}))\odot h_{\mathrm{non\text{-}scalar}} \right] \;.
\end{equation}
The gated features are further transformed by an equivariant linear projection and dropout:
\begin{equation}
x_i^{(t+1)}
=
\operatorname{Dropout}
\left(
W_{\mathrm{out}}
\operatorname{Gate}
\left(
W_{\mathrm{gate}}\operatorname{BN}(h_i^{(t)})
\right)
\right) \;.
\end{equation}
The final node representations $x_i^{(T)}$ obtained after $T$ message-passing layers are fed into two independent equivariant prediction heads. The inversion-odd polar vector representing the local geometric direction is predicted by the $1o$ head during pretraining:
\begin{equation}
p_i=\operatorname{Head}_{1o}(x_i^{(T)}) \;,
\end{equation}
Conversely, the inversion-even axial vector representing the atomic spin magnetic-moment direction is predicted by the $1e$ head during fine-tuning:
\begin{equation}
s_i=\operatorname{Head}_{1e}(x_i^{(T)}) \;.
\end{equation}
Both vector outputs are normalized to unit norm. For a generic output $v\in\{p_i, s_i\}$, the normalized prediction is
\begin{equation}
\hat{v}=\frac{v}{\lVert v \rVert_2 + \epsilon} \;,
\end{equation}
yielding the final polar-vector and axial-vector direction predictions $\hat{p}_i$ and $\hat{s}_i$, respectively.

\subsection{Training Strategy}

The training procedure comprises two successive stages: self-supervised pretraining and supervised fine-tuning, as illustrated in Fig.~\ref{fig1}. The pretraining stage learns symmetry-aware representations from local atomic environments, while fine-tuning adapts the pretrained model to magnetic-moment direction prediction.

\subsubsection{Self-supervised pretraining}
\label{sec:pretrain}

To construct general geometry-dependent directional targets from local crystalline environments, we exclude DFT-derived magnetic-moment labels during self-supervised pretraining and employ the minimum image convention to characterize interatomic geometries.

For each atom $i$, we derive two complementary targets from its periodic neighborhood $N(i)$. We assign each neighbor $j$ a weight $\alpha_{ij}=\exp(-d_{ij}/\sigma)$ with a decay length of $\sigma=0.3$~\AA. The weighted first moment of the minimum-image displacements defines a local polar direction,
\begin{equation}
\mathbf{q}_i=\sum_{j\in N(i)}\alpha_{ij}\mathbf{r}_{ij},
\qquad
\hat{q}_i=\frac{\mathbf{q}_i}{\lVert\mathbf{q}_i\rVert_2+\epsilon}.
\end{equation}
This target captures the directional imbalance of the neighborhood. The weighted second moment,
\begin{equation}
M_i=\sum_{j\in N(i)}{\alpha _{ij}\mathbf{r}_{ij}\mathbf{r}_{ij}^{\mathrm{T}}},
\end{equation}
captures the spatial distribution of neighbors even when their contributions to the first moment cancel. A unit eigenvector $e_{1,i}$ associated with the largest eigenvalue of $M_i$ defines the unoriented local principal axis.

We train the $1o$ head to align $\hat{p}_i$ with the polar direction and the $1e$ head to align $\hat{s}_i$ with the unsigned axis. The corresponding node-averaged losses are
\begin{align}
\mathcal{L}_{\mathrm{dir}}
&=\frac{1}{N}\sum_{i=1}^{N}
  \left(1-\hat{p}_i\cdot\hat{q}_i\right),\\
\mathcal{L}_{\mathrm{axis}}
&=\frac{1}{N}\sum_{i=1}^{N}
  \left(1-\left|\hat{s}_i\cdot e_{1,i}\right|\right),
\end{align}
where $N$ is the number of nodes in the batch. The absolute projection makes the axis loss independent of the sign assigned to the eigenvector and compatible with the inversion-even output of the $1e$ head. We jointly optimize both targets using
\begin{equation}
\mathcal{L}_{\mathrm{pre}}
=\mathcal{L}_{\mathrm{dir}}+0.3\,\mathcal{L}_{\mathrm{axis}}.
\end{equation}
Together, the two tasks train the shared backbone to encode both local asymmetry and the principal orientation of the atomic neighborhood before magnetic supervision is introduced.

\subsubsection{Supervised fine-tuning}
\label{sec:fine-tune}

We initialize the backbone with pretrained weights and supervise its axial-vector predictions at magnetic sites using reference magnetic-moment directions. For each crystal $c$, we define a sign-invariant directional loss averaged over the labeled magnetic sites $\mathcal{M}_c$,
\begin{equation}
\ell_c=\frac{1}{|\mathcal{M}_c|}
\sum_{i\in\mathcal{M}_c}\left(1-\left|\hat{s}_i\cdot\hat{m}_i\right|\right),
\end{equation}
where $\hat{m}_i$ is the normalized reference moment at site $i$. The absolute cosine similarity removes the sign ambiguity of individual moment directions, treating parallel and antiparallel orientations as equivalent. For structures with available energy above the convex hull, an exponential stability-based weighting is applied to the fine-tuning loss.

\section{DFT Validation and Model Refinement}
\label{sec:htp}
\label{sec:refinement}
To assess the physical reliability of the predicted magnetic configurations, we perform high-throughput DFT calculations initialized with magnetic moments predicted by the deep equivariant neural network. The DFT-converged magnetic configurations further expand the available training dataset and enable iterative model refinement.

\begin{figure*}
	\includegraphics[width=\textwidth]{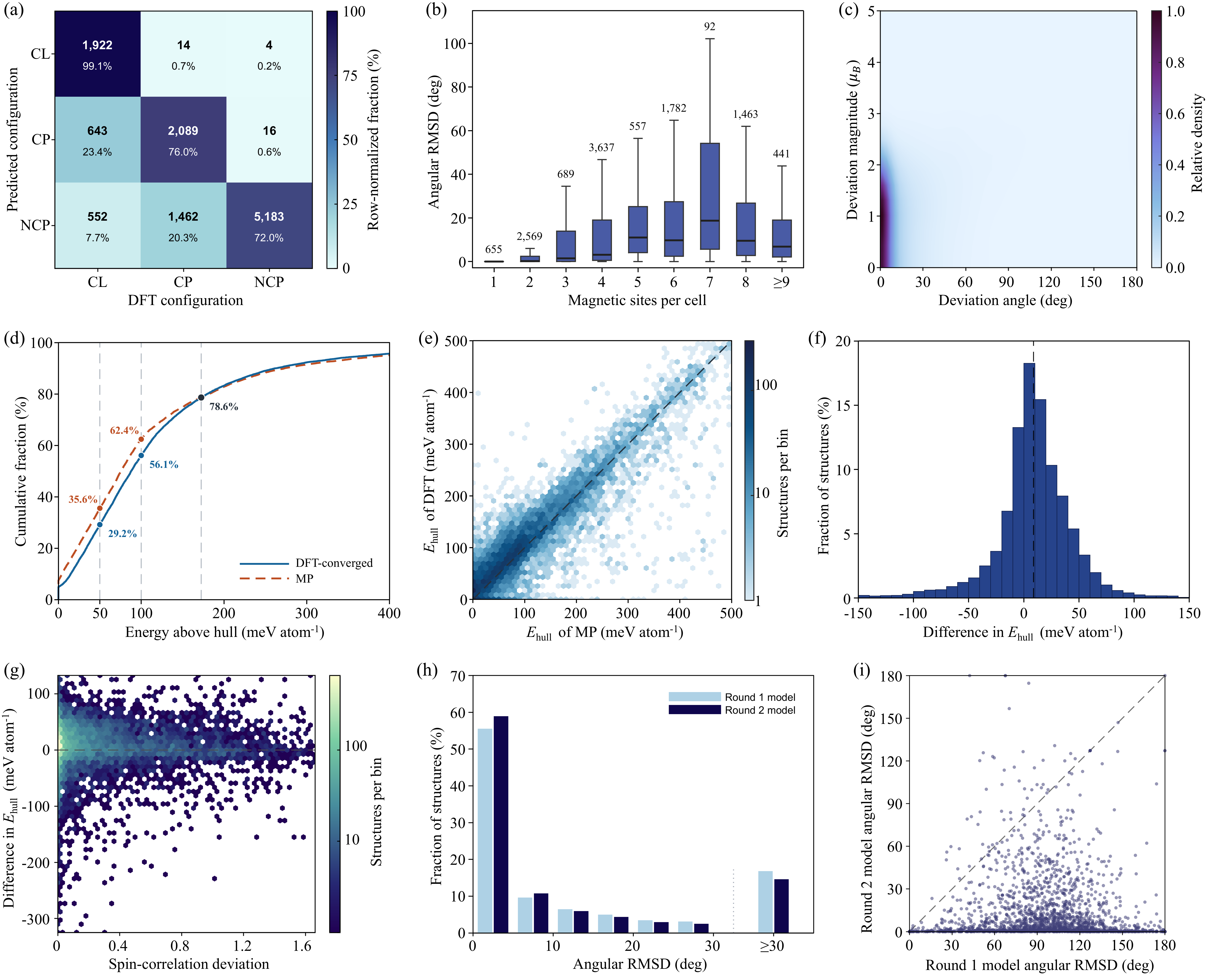}
	\caption{\label{fig3}
 DFT validation of predicted magnetic configurations and iterative model refinement. (a) Transition matrix from predicted to DFT-converged magnetic-configuration classes, with percentages normalized within each predicted class. (b) Structure-level angular RMSD between predicted and DFT-converged magnetic-moment directions, grouped by the number of magnetic sites per unit cell. Centre lines indicate medians, boxes span the interquartile range (IQR), and whiskers extend to the most extreme values within $1.5 \times \mathrm{IQR}$ of the corresponding quartiles. (c) Joint distribution of angular deviation and absolute magnitude difference between predicted and DFT-converged atomic magnetic moments, with colour indicating peak-normalized density. (d) Cumulative distributions of energy above the hull ($E_{\mathrm{hull}}$) for original MP entries and their DFT-converged magnetic configurations. (e) Paired comparison of  $E_{\mathrm{hull}}$ between these two sets, with colour indicating the number of materials per hexagonal bin on a $\log_{10}$ scale. (f) Distribution of paired differences in $E_{\mathrm{hull}}$, defined as the DFT-derived value minus the original MP value. (g) Paired difference in $E_{\mathrm{hull}}$ versus spin-correlation change between predicted and DFT-converged magnetic configurations, with colour indicating the number of materials per hexagonal bin on a $\log_{10}$ scale. (h) Percentage distributions of structure-level angular RMSD for all materials in rounds 1 and 2. (i) Paired comparison of angular RMSD for the round-1 and round-2 models against a shared round-2 DFT reference.
}
\end{figure*}

\subsection{DFT-derived magnetic configurations}

Noncollinear DFT calculations are performed on selected MP compounds following the workflow detailed in Supplementary Section~2. The magnetic symmetries of the predicted and DFT-converged configurations are subsequently identified within the framework of spin space group theory using \texttt{FINDSPINGROUP}~\cite{Yu2026Identifying}. 

We first examine the distribution of predicted magnetic-configuration classes and their transitions upon DFT convergence (Fig.~\ref{fig3}(a)). Among the 11,885 structures analysed, the model predicts collinear (CL), coplanar (CP), and noncoplanar (NCP) configurations in 16.3\%, 23.1\% and 60.6\% of cases, respectively, with more complex noncoplanar spin arrangements predominating. After DFT convergence, however, these fractions shift to 26.2\%, 30.0\% and 43.8\%, respectively, reflecting a redistribution towards simpler spin geometries, primarily through NCP-to-CP and CP-to-CL transitions. Despite this redistribution, 77.4\% of the structures retain their predicted class, with retention rates of 99.1\%, 76.0\% and 72.0\% for CL, CP and NCP configurations, respectively.

Atomic magnetic moments also largely retain their predicted directions upon DFT convergence (Fig.~\ref{fig3}(b,c)). To quantify directional deviations, we define the structure-level angular root-mean-square deviation (RMSD) as $R_{\theta,s}=[|V_s|^{-1}\sum_{i\in V_s}\theta_{si}^{2}]^{1/2}$, where $\theta_{si}=(180/\pi)\arccos(\hat{\mathbf{m}}_{si}^{\mathrm{pred}}\cdot\hat{\mathbf{m}}_{si}^{\mathrm{DFT}})$ is the angular deviation in degrees between the predicted and DFT-converged magnetic moments at site $i$ of structure $s$. Here, $\hat{\mathbf{m}}$ denotes the normalized magnetic-moment vector and $V_s$ is the set of sites with moment magnitudes exceeding $0.1\,\mu_{\mathrm B}$ in both configurations. The median angular RMSD generally increases with the number of input magnetic sites, reaching a maximum of $18.7^\circ$ for structures with seven magnetic sites. Notably, the seven-site group contains only 92 structures, considerably fewer than those in most other groups. At the atomic level, the joint distribution of $\theta_{si}$ and the absolute difference in moment magnitude $\big|\,\|\mathbf{m}_{si}^{\mathrm{DFT}}\|-\|\mathbf{m}_{si}^{\mathrm{pred}}\|\,\big|$ is concentrated within angular deviations below $30^\circ$ and magnitude differences below $2 \mu_{\mathrm B}$ (Fig.~\ref{fig3}(c)), consistent with orientation-focused training while local magnitudes equilibrate during self-consistency.

Beyond the fidelity of individual magnetic-moment predictions, the thermodynamic stability of the resulting magnetic configurations is a key criterion for assessing the model. Taking the energy above the convex hull ($E_{\mathrm{hull}}$) of the original MP entries as a benchmark, we calculate $E_{\mathrm{hull}}$ for the DFT-converged magnetic configurations following the protocol detailed in Supplementary Section~3. Across the 11,626 matched materials, the DFT-converged configurations are slightly less concentrated near the convex hull than the original MP entries (Fig.~\ref{fig3}(d)). The fractions within 50 and 100~meV~atom$^{-1}$ of the hull decrease from 35.6\% to 29.2\% and from 62.4\% to 56.1\%, respectively. This trend, however, reverses at higher energies. The two cumulative distributions intersect at approximately 170~meV~atom$^{-1}$, with the proportion of materials lying more than 400~meV~atom$^{-1}$ above the hull falling from 4.9\% to 4.3\%.

A material-by-material comparison reveals a more nuanced picture of the energetics of the DFT-converged magnetic configurations (Fig.~\ref{fig3}(e)). The high-density band along the diagonal indicates that these configurations generally exhibit energetic stability comparable to that of the original collinear magnetic configurations in MP. Notably, 34.2\% of the materials lie below the diagonal, highlighting the ability of the model to access magnetic states that are energetically more favourable than their MP counterparts. Furthermore, for materials with $E_{\mathrm{hull}}^{\mathrm{MP}}=E_{\mathrm{hull}}^{\mathrm{DFT}}=0$ when evaluated with the original MP entries retained, the DFT-converged configuration supersedes or matches the MP entry on the convex hull, indicating a magnetic state of equal or lower energy. Although increases in $E_{\mathrm{hull}}$ are also observed, consistent with the cumulative distributions, these cases are predominantly concentrated near the diagonal, suggesting that the associated energy penalties are typically modest. This observation is further supported by the distribution of paired energy differences, defined as $\Delta E_{\mathrm{hull}}=E_{\mathrm{hull}}^{\mathrm{DFT}}-E_{\mathrm{hull}}^{\mathrm{MP}}$ (Fig.~\ref{fig3}(f)). The distribution peaks in the 0--10~meV~atom$^{-1}$ interval with a modest positive median of $+8.9$~meV~atom$^{-1}$, and 85.1\% of the materials exhibit energy differences within $\pm 50$~meV~atom$^{-1}$. Taken together, these results suggest that the thermodynamic stability of the DFT-converged magnetic configurations largely reflects that of the original MP entries, with magnetic reconfiguration introducing relatively modest energetic perturbations.

To link magnetic-ordering fidelity directly with energetics, we examine the joint distribution of $\Delta E_{\mathrm{hull}}$ and the pairwise spin-correlation change ($D_s$) between the predicted and DFT-converged configurations (Fig.~\ref{fig3}(g)). The latter is defined as
\begin{align}
\begin{gathered}
D_s = \left[
\frac{1}{|\mathcal{P}_s|}
\sum_{(i,j)\in\mathcal{P}_s}
\left(C_{s,ij}^{\mathrm{DFT}}
-C_{s,ij}^{\mathrm{pred}}\right)^2
\right]^{1/2},\\[6pt]
C_{s,ij}^{\alpha} =
\frac{\mathbf{m}_{si}^{\alpha}\cdot\mathbf{m}_{sj}^{\alpha}}
{\|\mathbf{m}_{si}^{\alpha}\|\,\|\mathbf{m}_{sj}^{\alpha}\|},
\quad \alpha\in\{\mathrm{pred},\mathrm{DFT}\}.
\end{gathered}
\end{align}
where $\mathcal{P}_s$ denotes the set of magnetic-site pairs in structure $s$. This correlation map distinguishes four physically meaningful regimes. Configurations with $D_s\approx 0$ and $\Delta E_{\mathrm{hull}}<0$ represent direct predictions of magnetic states that are energetically more favourable than their MP counterparts, with the predicted relative spin arrangements largely preserved upon DFT convergence. By contrast, configurations with $D_s\approx 0$ and $\Delta E_{\mathrm{hull}}>0$ correspond to candidate metastable magnetic states, retaining their predicted spin arrangements despite lying energetically above the MP reference. At larger $D_s$, negative $\Delta E_{\mathrm{hull}}$ indicates that model-derived initial configurations can still guide self-consistent DFT calculations towards lower-energy magnetic basins despite substantial spin rearrangement. Conversely, large $D_s$ accompanied by positive $\Delta E_{\mathrm{hull}}$ identifies less successful predictions in terms of both magnetic fidelity and energetic favourability. These observations highlight the dual role of the model in directly predicting energetically favourable magnetic configurations and guiding the first-principles exploration of the magnetic energy landscape.

\subsection{Model refinement and performance assessment}

A central bottleneck in data-driven magnetic structure prediction is the scarcity of experimentally determined magnetic structures. In the first round (R1), supervised fine-tuning relies on approximately 2,500 entries from MAGNDATA. The R1 high-throughput DFT calculations substantially expand the pool of magnetic configurations available for learning, enabling us to further fine-tune the R1 model with the DFT-converged configurations of 9,640 materials. The refined model is subsequently applied to a new set of materials to initialize a second round (R2) of high-throughput DFT calculations.

Following model refinement, the angular RMSD distribution exhibits a systematic shift towards smaller deviations in R2 (Fig.~\ref{fig3}(h)). Compared with R1, R2 increases the fraction of structures with angular RMSD below $5^\circ$ from 55.5\% to 58.9\% and the cumulative fraction below $10^\circ$ from 65.1\% to 69.7\%. This shift is accompanied by lower fractions across all higher-deviation intervals, with the $\geq 30^\circ$ tail decreasing from 16.8\% to 14.6\%. A paired comparison of the R1 and R2 angular RMSDs against a common set of DFT-converged configurations from R2 reveals a predominance of structures below the diagonal, indicating smaller deviations for R2 (Fig.~\ref{fig3}(i)). Although this comparison remains conditional on the R2-initialized DFT reference, it provides complementary evidence of improved directional fidelity in the refined model. Together, these results highlight the potential of first-principles-guided iterative learning to alleviate the constraints imposed by scarce experimental data and enhance the reliability of magnetic-structure predictions.

\section{Magnetic Structures and Physical Properties}
\label{sec:properties}

Our predictions and subsequent DFT validation reveal a rich variety of magnetic orders. Within the framework of spin and magnetic space group theory, we characterize the symmetry of each magnetic configuration and identify its symmetry-allowed electronic and transport responses (Supplementary Section~4). Below we examine representative structures and their symmetries, illustrating their physical implications through altermagnetic spin splitting, anomalous Hall conductivity and the nonlinear Hall effect.

\subsection{Altermagnetism}
\label{sec:altermagnets}

\begin{figure}
	\includegraphics[width=\columnwidth]{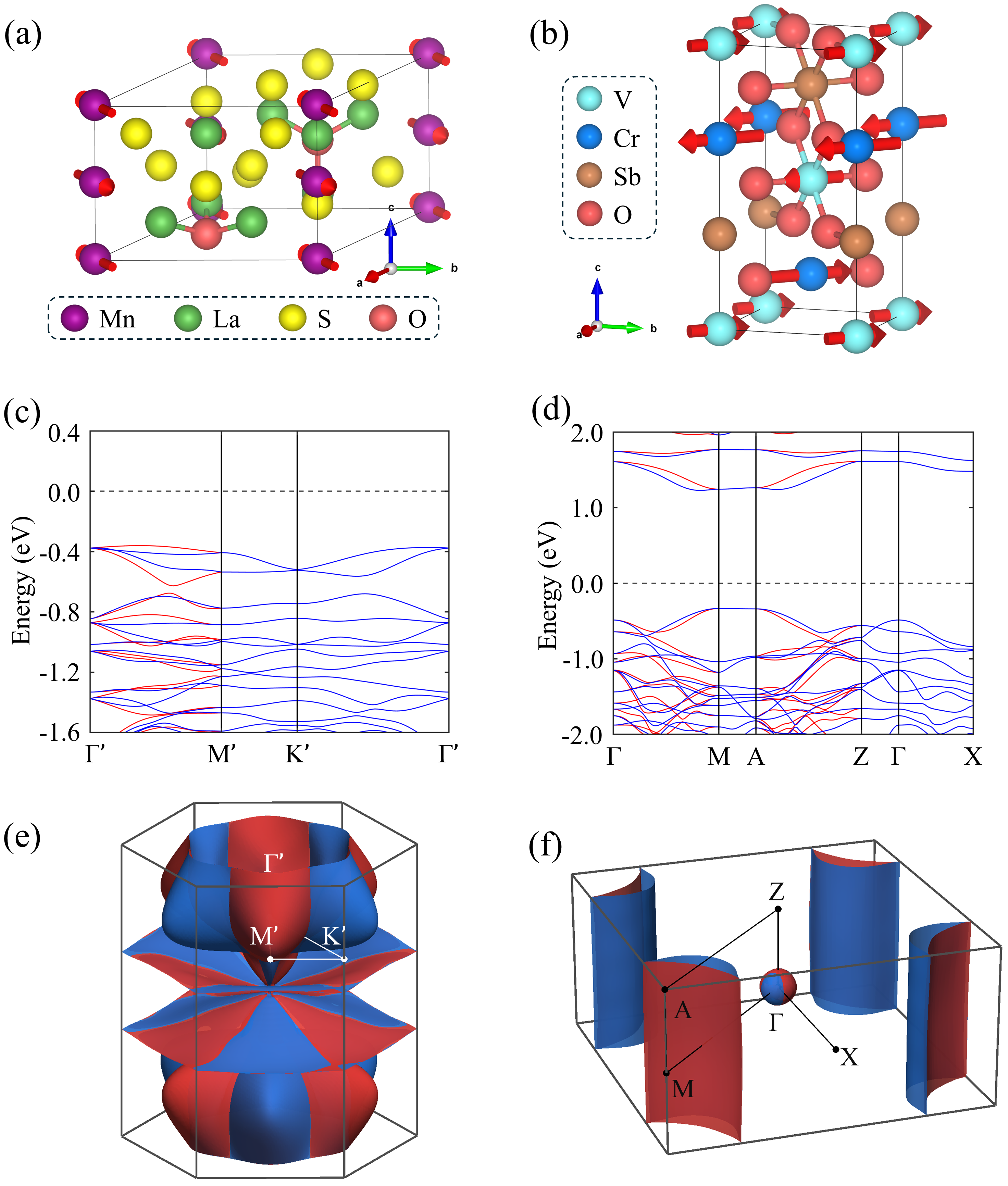}
	\caption{\label{fig4}Altermagnetic structures and nonrelativistic spin splitting. Collinear altermagnetic order in (a) La$_4$MnS$_6$O and (b) VCrSbO$_6$, with arrows indicating the DFT-converged magnetic moments. (c,d) Corresponding spin-resolved band structures calculated without spin--orbit coupling (SOC). (e,f) Interpolated three-dimensional constant-energy surfaces of the valence bands at $-0.4$ and $-0.5$~eV, respectively. Red and blue denote the spin-up and spin-down channels, respectively.}
\end{figure}

Hexagonal La$_4$MnS$_6$O (mp-18292) crystallizes in space group $P6_3mc$. The predicted orientations of the two Mn moments remain essentially unchanged upon DFT convergence, with an angular RMSD of $0.066^\circ$. During self-consistency, the small La moments drop below $0.008\,\mu_{\mathrm B}$ and the initially noncoplanar configuration relaxes into a compensated collinear state. The converged magnetic structure belongs to the oriented spin space group (OSSG) $P^{-1}{6_3}^1\mathrm{m}^{-1}\mathrm{c}^{\infty \mathrm{m}}1$, with two Mn moments of $4.48\,\mu_{\mathrm B}$ each aligned antiparallel along the in-plane $[110]$ axis (Fig.~\ref{fig4}(a)). The oppositely magnetized Mn layers are separated by $c/2$. Although a translation by $c/2$ maps the Mn sites onto one another, their local ligand environments differ by a $60^\circ$ rotation, as reflected by the triangles formed by the short Mn--S bonds. The two magnetic sublattices are thus related by a $6_3$ screw operation rather than by translation or inversion, establishing the altermagnetic character of this configuration. The resulting nonrelativistic spin splitting exhibits $g$-wave symmetry with four symmetry-protected nodal planes passing through $\Gamma$. Away from these planes, pronounced spin splitting emerges along $\Gamma'$--$\mathrm{M}'$ (Fig.~\ref{fig4}(c)). The three-dimensional spin-resolved constant-energy surfaces further illustrate the momentum-dependent separation of the two spin channels (Fig.~\ref{fig4}(e)).

Tetragonal VCrSbO$_6$ (mp-1216355) crystallizes in space group $P4_2nm$. Its predicted collinear order is preserved upon DFT convergence with an angular RMSD of $0.043^\circ$, retaining the OSSG $P\,{}^{-1}4_2\,{}^{-1}\mathrm{n}\,{}^{1}\mathrm{m}\,{}^{\infty\mathrm{m}}1$. The V and Cr moments lie nearly along the $[1\bar{1}0]$ axis and converge to $1.07$ and $2.94\,\mu_{\mathrm B}$, respectively (Fig.~\ref{fig4}(b)). Each spin sublattice contains one V and one Cr atom. The two sites of each magnetic species are related by a $4_2$ screw operation and carry equal and opposite moments, resulting in magnetic compensation within each species. This altermagnetic order gives rise to nonrelativistic spin splitting of $d_{xy}$ symmetry, as illustrated by the spin-resolved band structure and constant-energy surfaces (Fig.~\ref{fig4}(d,f)).

\subsection{Anomalous Hall effect}
\label{sec:ahc}

\begin{figure}
	\includegraphics[width=\columnwidth]{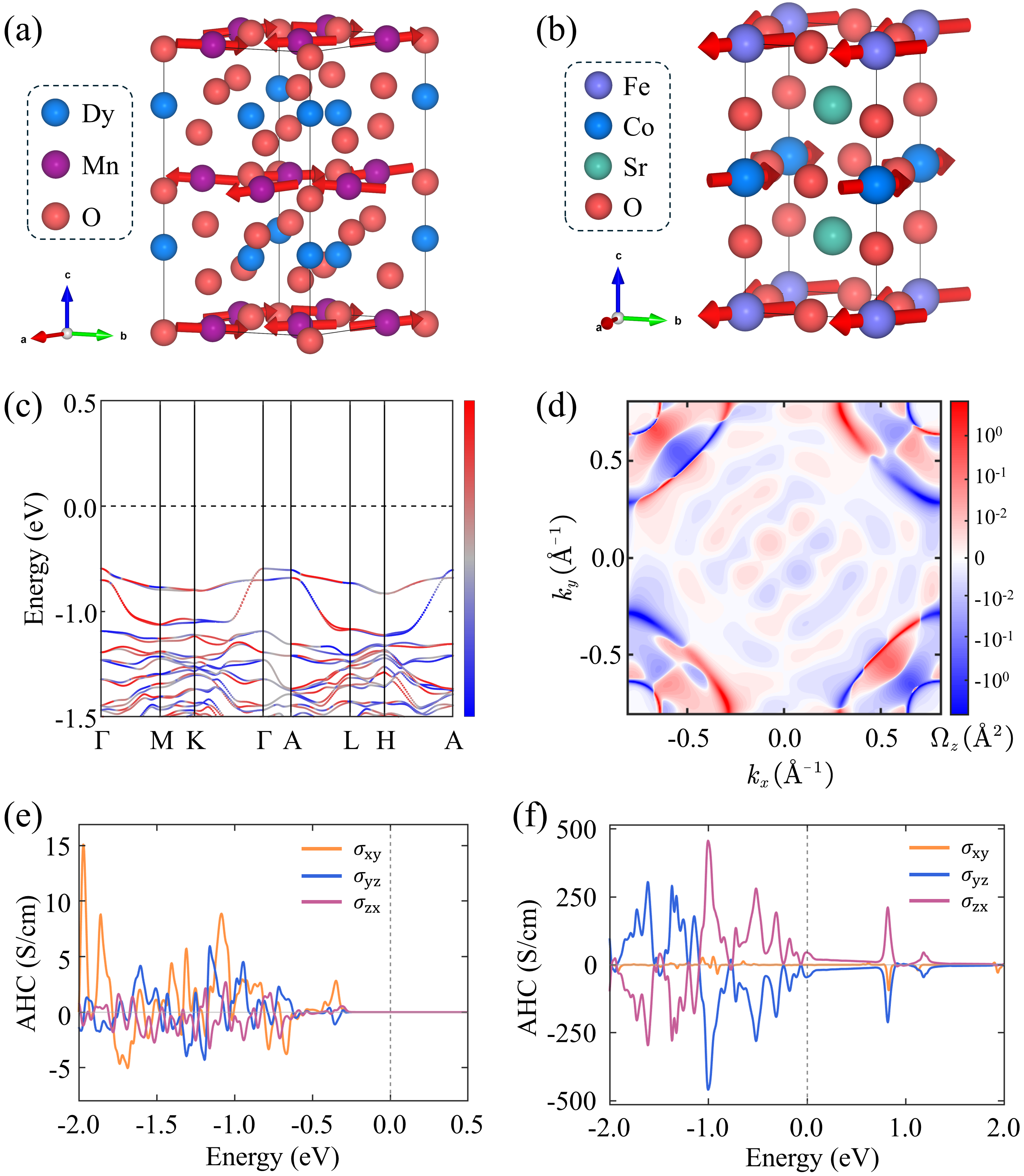}
	\caption{\label{fig5}Magnetic structures and anomalous Hall responses. Noncoplanar antiferromagnetic order in (a) DyMnO$_3$ and collinear ferrimagnetic order in (b) Sr$_2$FeCoO$_6$, with arrows indicating the DFT-converged magnetic moments. (c) Band structure of DyMnO$_3$ calculated without SOC, with colour indicating the spin projection along the $x$ direction. (d) Berry curvature $\Omega_z$ of Sr$_2$FeCoO$_6$ in the $k_z=0$ plane, summed over the occupied states below $E_{\mathrm F}$. Anomalous Hall conductivities of (e) DyMnO$_3$ and (f) Sr$_2$FeCoO$_6$ calculated with SOC.}
\end{figure}

Hexagonal DyMnO$_3$ (mp-542479) crystallizes in space group $P6_3cm$. Upon DFT convergence, the predicted noncoplanar order of its six Mn moments is preserved with an angular RMSD of $0.033^\circ$, retaining the OSSG $C\,^{2_{100}}\mathrm{m}^{2_{010}}\mathrm{c}^{2_{001}}2_1$. Within each triangular layer, two Mn moments form an angle of about $13.6^\circ$ while the third points nearly opposite to their vector sum (Fig.~\ref{fig5}(a)), yielding nearly equal and opposite net layer moments of $3.84\,\mu_{\mathrm B}$ each. Although the moments within each layer are nearly coplanar, the two spin planes form an angle of $79.5^\circ$, in close agreement with the predicted value of $79.4^\circ$. This relative orientation gives rise to an overall noncoplanar magnetic structure with no common spin-reflection symmetry. Without spin--orbit coupling (SOC), the spin space group permits momentum-dependent spin splitting (Fig.~\ref{fig5}(c)), whereas the two perpendicular mirror operations, each paired with a spin rotation, forbid an intrinsic anomalous Hall response. With SOC, the magnetic space group $Cm$ permits an anomalous Hall vector only along the mirror normal (Fig.~\ref{fig5}(e)).

Tetragonal Sr$_2$FeCoO$_6$ (mp-1218834) crystallizes in space group $P4/mmm$. The predicted antiparallel alignment of the Fe and Co moments along the $[1\bar{1}0]$ axis is preserved upon DFT convergence with a negligible angular RMSD, retaining the OSSG $P^14/^1\mathrm{m}^1\mathrm{m}^1\mathrm{m}^{\infty \mathrm{m}}1$ (Fig.~\ref{fig5}(b)). The Fe and Co moments converge to $3.94$ and $2.52\,\mu_{\mathrm B}$, respectively, yielding a net moment of $1.42\,\mu_{\mathrm B}$ per Fe--Co pair without spin canting. The resulting collinear ferrimagnetic order belongs to the magnetic space group $Cmm'm'$, which confines the anomalous Hall vector to the common spin axis. Consistent with this symmetry constraint, $\sigma_{yz}\simeq-\sigma_{zx}\simeq-460$~S\,cm$^{-1}$ at $1.0$~eV below the Fermi level (Fig.~\ref{fig5}(f)).

\subsection{Nonlinear Hall effect}
\label{sec:nlhe}

\begin{figure}
	\includegraphics[width=\columnwidth]{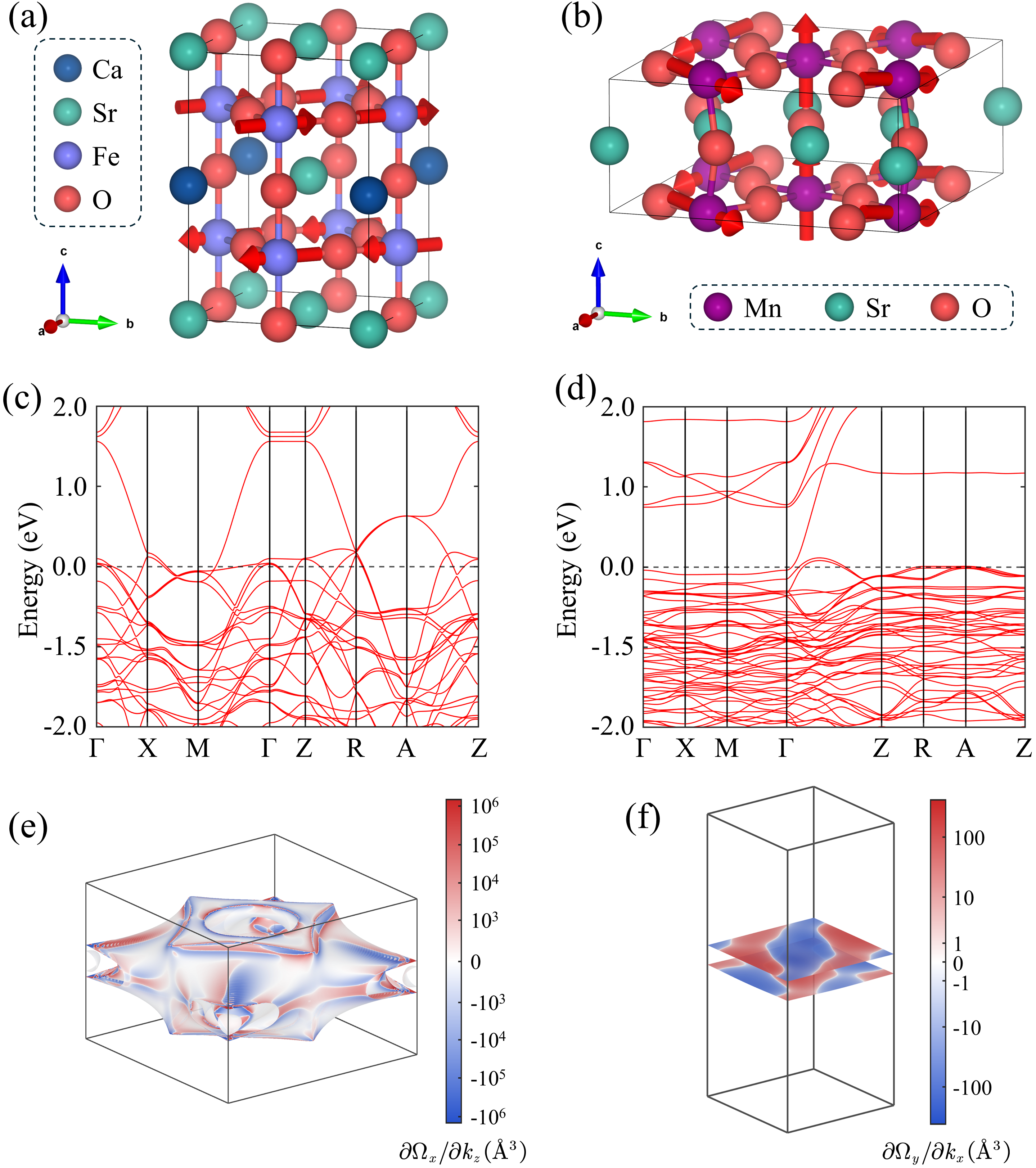}
	\caption{\label{fig6}Magnetic structures and nonlinear Hall responses. Weakly canted magnetic order in (a) Sr$_3$CaFe$_4$O$_{12}$ and noncoplanar umbrella order in (b) Sr$_5$Mn$_5$O$_{13}$, with arrows indicating the DFT-converged magnetic moments. (c,d) Corresponding electronic band structures calculated with SOC. (e,f) Three-dimensional constant-energy surfaces coloured by the Berry curvature derivatives $\partial\Omega_x/\partial k_z$ and $\partial\Omega_y/\partial k_x$, respectively. Red and blue denote positive and negative values, respectively, on logarithmic scales.}
\end{figure}

Tetragonal Sr$_3$CaFe$_4$O$_{12}$ (mp-1076424) crystallizes in space group $P4/mmm$. Upon DFT convergence, the net moments of the two Fe layers retain their predicted antiparallel alignment while the intralayer moments align almost parallel, yielding a nearly compensated magnetic state (Fig.~\ref{fig6}(a)). Despite the centrosymmetric crystal structure, the magnetic configuration belongs to the noncentrosymmetric OSSG $P^{2_{001}}4^1\mathrm{m}^{2_{001}}\mathrm{m}$. In the mirror-symmetric limit described by the magnetic space group $Cm$, the diagonal mirror imposes $D_{zx}=-D_{zy}$ on the Berry curvature dipole, allowing a nonlinear Hall current along $[110]$ under an electric field along the $c$ axis.

Tetragonal Sr$_5$Mn$_5$O$_{13}$ (mp-603888) crystallizes in space group $P4/m$. The predicted noncoplanar umbrella structure is preserved upon DFT convergence with an angular RMSD of $0.86^\circ$, retaining the OSSG $P^{4_{001}^{1}}4/^1\mathrm{m}$ (Fig.~\ref{fig6}(b)). All five Mn sites lie in a single crystallographic plane, and the polar angle of the four tilted moments relative to the positive $c$ axis changes slightly from the predicted $110.3^\circ$ to $111.1^\circ$. The generator $[4_{001}\parallel 4_{001}]$ enforces cancellation of the in-plane components of the four tilted Mn moments while allowing a net moment along the $c$ axis. The fifth Mn moment aligned along the positive $c$ axis only partially compensates their negative axial components. Combining $[4_{001}\parallel 4_{001}]^2=[2_{001}\parallel 2_{001}]$ with the horizontal mirror operation $[1\parallel m_{001}]$ yields the spin-coupled inversion $[2_{001}\parallel\bar{1}]$. With SOC, spins transform as axial vectors under spatial symmetry operations. Both the horizontal mirror and spin-coupled inversion symmetries are therefore lost while the fourfold rotation is preserved, reducing the symmetry to the magnetic space group $P4$. This symmetry permits an antisymmetric Berry curvature dipole component $D_{xy}=-D_{yx}$, allowing a nonlinear Hall current along the $c$ axis under an in-plane electric field (Fig.~\ref{fig6}(f)).

\section{CONCLUSION}
\label{sec:CONCLUSION}

In summary, we have developed an $\mathrm{E}(3)$-equivariant graph neural network that directly predicts atom-resolved magnetic moment directions as axial vectors from crystal structures alone, without explicit enumeration of candidate spin arrangements. Geometry-guided self-supervised pretraining followed by supervised fine-tuning mitigates the limitations imposed by the scarcity of experimentally determined magnetic structures. High-throughput noncollinear DFT calculations demonstrate that the predicted magnetic moment orientations are largely preserved upon self-consistent convergence and yield energetically competitive magnetic states. Incorporating the DFT-converged configurations into the training dataset forms a closed-loop workflow for iterative model refinement that further improves predictive accuracy. Spin and magnetic space group analysis reveals diverse magnetic orders and their symmetry-allowed physical properties. Our work establishes a scalable framework for predicting complex magnetic structures and exploring their associated physical properties, opening new opportunities for the discovery of functional magnetic materials.

\begin{acknowledgments}
We acknowledge the financial support by National Natural Science Foundation of China (Nos. 11874113, 62474041, 12274078), Natural
Science Foundation of Fujian Province of China (Nos. 2025J02018, 2023J01519).
\end{acknowledgments}

\bibliography{apssamp}

\end{document}